\documentclass{ifacconf}

\usepackage{graphicx}      % include this line if your document contains figures
\usepackage{natbib}        % required for bibliography
\usepackage{amssymb}
\usepackage{amsmath}
\usepackage{algorithm}
\usepackage{algpseudocode}
\usepackage{xcolor}
\begin{document}
\begin{frontmatter}

\title{Interpretable Exercise Recommendation through Stochastic Control\thanksref{footnoteinfo}} 

\thanks[footnoteinfo]{This work was supported as a part of NCCR Automation, a National Centre of Competence in Research, 
funded by the Swiss National Science Foundation (grant number 51NF40\_225155)}

\author[First]{Liam Cregg} 
\author[Second]{and John Lygeros} 

\address[First]{ETH Zurich, 8092 Zurich, Switzerland (e-mail: lcregg@ ethz. ch).}
\address[Second]{ETH Zurich, 8092 Zurich, Switzerland (e-mail: jlygeros@ ethz. ch).}

\begin{abstract}                % Abstract of 50--100 words
We study the problem of personalized exercise recommendation to students in an online learning platform. We propose a framework based on partially observed Markov decision processes and 
item response theory to develop an interpretable model which achieves competitive performance on knowledge tracing benchmarks. A recommender based on a Monte Carlo tree search algorithm is presented.
We also demonstrate that our model can be used to identify problematic questions within the question set, providing further utility to instructors.
\end{abstract}


\end{frontmatter}
%===============================================================================

\section{Introduction}\label{sec:introduction}
The rise of online learning platforms has transformed the education landscape, improving accessibility for students and flexibility for instructors.
One key benefit of these platforms is their capacity for \emph{personalization}; while traditional one-to-many learning usually assigns the same set of exercises
to all students, in these online learning environments each student can be recommended different exercises based on their 
evolving knowledge of the subject. Current systems typically estimate a student's knowledge through a \emph{knowledge tracing} (KT) algorithm, based on their
prior history of exercise-answer pairs. This knowledge estimate is then supplied to a recommendation system that attempts to identify productive exercises for the
student. While promising in simulation, current methods have a few shortcomings, including: 1) lack of interpretability of the model components, 2) dependence
on a pre-established exercise set, and 3) poor scalability with respect to the history length and/or size of the exercise set.

In this work, we address these issues by studying exercise recommendation as a partially observable Markov decision process (POMDP). While previous works have tackled
this problem from an optimal control perspective (for example, as a fully observable Markov decision process), this often fails to account for the sources of 
randomness in the system. Further, existing POMDP approaches assume very simplified learning models.

We relax these assumptions by parameterizing our POMDP with neural networks, while imposing structural constraints to maintain interpretability.
Inspired by recent successes in the KT literature using high-dimensional embeddings of exercise texts, we use this embedding space as the action space of our POMDP, which
helps generalize to new exercises and ensures scalability.
We find that our approach leads to an exercise recommender which has interpretable components for both the learner and the exercise models, generalizes to 
new exercises, and scales well with student history and the exercise set.

\section{Prior Work}\label{sec:prior_work}
\subsection{Knowledge Tracing}\label{sec:knowledge_tracing}
Knowledge tracing (KT) is the task of modelling a student's evolving knowledge state over time based on their history of exercises and answers. 
For a detailed survey of the KT literature, we refer the reader to \cite{Abdelrahman2023} and \cite{Shen2024},
but we cover the prior research most relevant to our approach here. 

Traditional methods of KT include Bayesian knowledge tracing (BKT) from \cite{Corbett1995KnowledgeTM} and item-response theory (IRT) from
\cite{Rasch1993ProbabilisticMF}. Both of these methods impose very restrictive models on the student's knowledge transitions and the answer probabilities, so they 
often fail to accurately predict student behavior. However, they are highly interpretable and thus useful in educational settings.

On the other hand, machine learning approaches have allowed for greatly improved predictive power, which led to Deep Knowledge Tracing (DKT) by \cite{Piech2015DKT}. Since
then, many variants have been suggested, such as dynamic key-value memory networks in \cite{Zhang2017} and attentive knowledge tracing in \cite{Ghosh2020}. While powerful for next-answer
prediction, these methods are typically less interpretable and thus may be less helpful for instructors. They also raise the question of whether next-answer prediction actually leads
to accurate knowledge estimation, which is studied in \cite{Yin2023}.

Recently, in \cite{Ozyurt2025}, the use of high-dimensional embeddings for exercise texts was studied. It was shown that these embeddings can be trained to align 
exercises which target similar \emph{knowledge concepts} (KCs), and that they are useful for KT algorithms. Importantly, even more traditional KT methods can reach near state-of-the-art
predictive performance when equipped with these trained embeddings. \cite{Ozyurt2025} also introduce a method for automatically generating a KC mapping from the exercise text, which is often not available and can be expensive to obtain.
Finally, most of the KT literature studies the case where the student answer is only correct or incorrect, which is limiting for certain question types. \cite{Wang2012} include side information into the KT framework by studying the time spent on exercises.

\subsection{Exercise Recommendation}
KT algorithms are often used as part of an exercise recommender system, which attempts to identify productive exercises for a student based on their knowledge state.
The connection between KT and exercise recommendation is made at a high level in the KLI framework \cite{Koedinger2012}, and some early works which use KT for exercise recommendation
include \cite{Ai2019ConceptAwareDK} and \cite{Kim2021}. However, these methods require a mapping from exercises to knowledge concepts, which may not be available and can be expensive to obtain 
(this is addressed in \cite{Ozyurt2025}).
Other works such as \cite{Cai2019} only recommend at the KC level, which can lead to poor performance and lack of interpretability.
Further, these methods are computationally expensive, as they require the entire student history at each time step.
They also require a large number of forward passes through the KT model to compute the reward for each exercise.

A more recent work on exercise recommendation is ExRec \cite{Ozyurt2026Personalized}, which uses a recurrent neural network to remove the dependence on the entire student history, 
and uses a trained neural network to compute the reward for each exercise. However, training this neural network itself still requires a large number of forward passes through the KT model.
Further, the knowledge state is defined using the average predicted probability of a correct answer across the exercise set.
This makes the knowledge state sensitive to the exercise set, is less interpretable, and can be expensive to compute when the exercise set is large.

For planning, most works on exercise recommendation use a fully observable Markov decision process (MDP) formulation (such as \cite{Ai2019ConceptAwareDK}, \cite{Cai2019}, \cite{Ozyurt2026Personalized}), 
which fails to account for the sources of randomness in the system. It also means that there is no way to evaluate the uncertainty in the knowledge state, which can be important for making recommendations.
Further, we will see that modeling the problem as POMDP allows us to evaluate the quality of exercises in a more principled way, which can be used to improve the exercise set.
A few works do use a POMDP formulation, such as \cite{Rafferty2016}, but they assume very simple models for the knowledge state and the observations, which limits their real-world application.

\section{POMDP Formulation}\label{sec:modeling}
We model the exercise recommendation problem as a partially observable Markov decision process (POMDP), which is defined by the tuple $(\mathcal{X}, \mathcal{A}, \mathcal{Y}, T, O, R)$, where:
\begin{itemize}
    \item $\mathcal{X}$ is the state space, which represents the student's knowledge state.
    \item $\mathcal{A}$ is the action space, which represents the exercises that can be recommended to the student.
    \item $\mathcal{Y}$ is the observation space, which represents the student's answer to an exercise.
    \item $T: \mathcal{X} \times \mathcal{A} \times \mathcal{O} \times \mathcal{X} \to [0,1]$ is the transition probability function, which gives the probability of transitioning from one knowledge state to another given an exercise and an observation.
    \item $O: \mathcal{X} \times \mathcal{A} \times \mathcal{O} \to [0,1]$ is the observation probability function, which gives the probability of observing a certain answer given a knowledge state and an exercise.
    \item $R: \mathcal{X} \times \mathcal{A} \to \mathbb{R}$ is the reward function, which gives the reward for recommending a certain exercise given a knowledge state.
\end{itemize}
In the POMDP literature, typically the transition probability function $T$ does not depend on the observation. Here we retain the explicit dependence on the observation, as we assume that there is a feedback mechanism which tells the student whether or not they were correct after each answer.
Thus the student's knowledge state may evolve differently depending on the correctness of their answer.

\subsection{Knowledge State}
Following \cite{Corbett1995KnowledgeTM} and many other works in the KT literature, we model the student's knowledge state as a vector of \emph{knowledge concepts} (KCs), which represent some set of skills that the instructor wants to teach. 
In general these can have different levels of granularity, and they can have dependencies between them. For example, in a mathematics course, one KC might be ``adding fractions'', while another might be ``solving linear equations''.
These KCs may be explicitly defined by the instructor, or they may be taken from some standard set of KCs for the subject, for example the \emph{Common Core State Standards for Mathematics} (\cite{CommonCoreStateStandard}).

Thus, our knowledge state $x(t)$ at time $t$ is given by
\[ x(t) = \begin{pmatrix} x_1(t) \\ 
  x_2(t) \\ 
  \vdots \\ 
  x_K(t) \end{pmatrix}  \in \mathcal{X} = \mathbb{R}^K\]
where $K$ is the number of knowledge concepts. Each $x_k(t)$ represents the student's knowledge of the $k$-th KC at time $t$. We allow this knowledge to be negative and to be unbounded, and we associate $x_k \to \infty$ as approaching total mastery of the KC, and $x_k \to -\infty$ as total misunderstanding of the KC.

\subsection{Exercises}
Following \cite{Ozyurt2025}, we represent exercises as high-dimensional embeddings of their text.
These embeddings are trained to align exercises which target similar KCs, so that the distance between two exercise embeddings is small if they target similar KCs and large if they target different KCs.
\cite{Ozyurt2025} also introduce a method for automatically generating a KC mapping from the exercise text, in case they are not avaiable.
For our experiments, we use the pre-trained embeddings from \cite{Ozyurt2025}, which are trained on the XES3G5M dataset from \cite{Liu2023}, containing student interactions from an online math learning platform.

Thus, our exercise (or action) $a(t)$ at time $t$ is given by
\[ a(t) \in \mathcal{A} \subseteq \mathbb{R}^E\]
where $E$ is the dimension of the embedding space, and the subset $\mathcal{A}$ depends on the embedding function used. While this action space is continuous, there are only finitely many actual questions embedded within it.

\subsection{Observations}
We model the student's answer to an exercise as a binary variable, where $y(t) = 1$ if the student answers correctly and $y(t) = 0$ if they answer incorrectly. 
This is a common assumption in the KT literature, and most of the available datasets only contain binary answer information. However, in general we could have more complex observations, 
for example by embedding the student's answer in a high-dimensional space as well.

\subsection{Transition and Observation Probabilities}
We consider the class of Gaussian state space models (GSSMs) for our transition and observation probabilities:
\begin{align}
    & T(x(t+1) | x(t), a(t), y(t))  \label{eq:transition_prob}\\
    & \qquad \qquad = \mathcal{N}(\mu_\theta(x(t), a(t), y(t)), \Sigma_\theta(x(t), a(t), y(t))) \nonumber \\
    & O(y(t) | x(t), a(t)) = \sigma(A_\theta(a(t))^T x(t) + b_\theta(a(t))) \label{eq:observation_prob}
  \end{align}
where $\mu_\theta$, $\Sigma_\theta$, $A_\theta$, and $b_\theta$ are non-linear functions parameterized by $\theta$, and $\sigma$ is the sigmoid function. We require that $A_\theta(a)$ has non-negative entries, to enforce the fact that positive knowledge correponds to a higher probability of correctness. In our implementation, we restrict $\Sigma_\theta$ to be diagonal for computational efficiency (and represent it as a vector), but this could alternatively be represented as a matrix to capture cross-KC correlations.

We choose this model class because it is quite flexible while still being interpretable. In particular, the observation model is inspired by the IRT model, whose parameters can be interpreted as follows:
the matrix $A_\theta(a(t))$ can be interpreted as a \emph{discrimination} parameter, which indicates how well the exercise $a(t)$ can discriminate
between students with different knowledge states. The vector $b_\theta(a(t))$ can be interpreted as a \emph{difficulty} parameter.

\subsection{Reward Function}
Our reward function can be defined in multiple ways, depending on the specific goals of the instructor. For example, if the goal is to maximize the student's knowledge at the end of a fixed time horizon, we can define the reward as the expected improvement in the knowledge state, which can be computed as
\begin{align*}
R(x(t), a(t)) &= \mathbb{E}_{x(t+1), y(t)}\left[\sum_k x_k(t+1) - x_k(t)\right] \\
&= \mathbb{E}_{y(t)}\left[\sum_k \mu_{\theta,k}(x(t), a(t), y(t)) - x_k(t)\right],
\end{align*}
where $\mu_{\theta,k}(t)$ is shorthand for the $k$-th component of $\mu_\theta(x(t), a(t), y(t))$. Alternatively, if the goal is to evaluate the student's knowledge state as accurately as possible, we can define the reward as the negative entropy of the knowledge state distribution, which can be computed as
\begin{align*}
R(x(t), a(t)) &= -\mathbb{E}_{x(t+1), y(t)}\left[\sum_k \log \Sigma_{\theta,k}(x(t), a(t), y(t))\right] \\
&= -\mathbb{E}_{y(t)}\left[\sum_k \log \Sigma_{\theta,k}(x(t), a(t), y(t))\right].
\end{align*}
We can also define the reward as a combination of these two objectives, or use only a subset of the KCs in the reward function, among other possibilities.

\subsection{Implementation and Training}
We compute $\mu_\theta$ and $\log \Sigma_\theta$ 
as linear functions of the output of a shared recurrent neural network (RNN). We use $A_\theta(a(t)) = \text{Softplus}(\text{MLP}_\theta(a(t)))$ and $b_\theta(a(t)) = \text{MLP}_\theta(a(t))$, where $\text{MLP}_\theta$ is a multi-layer perceptron.
The softplus function guarantees that higher knowledge states lead to higher probabilities of a correct answer.

We train the parameters by performing stochastic gradient descent on a tailored loss function composed of three parts (see also \cite{Kingma2022} for details on training probabilistic models like ours). The first component is the standard binary cross-entropy loss, so that our model accurately predicts student answers,
\begin{align*}
  L_1(\theta) &= - y \log \hat{y} + (1 - y) \log (1 - \hat{y}),
\end{align*}
where $\hat{y}$ is the predicted probability of a correct answer (using the RNN to compute $\mu_\theta$ and $\Sigma_\theta$, then sampling from \eqref{eq:transition_prob} and using \eqref{eq:observation_prob} to obtain the predicted probability) and $y$ is the observed answer. The second component is a Kullback-Leibler (KL) divergence term, which acts to regularize $\mu_\theta$ and $\Sigma_\theta$ towards a standard normal distribution. This helps prevent overfitting and aids in interpretability. The KL loss is calculated as
\begin{align*}
  L_2(\theta) = - \frac{1}{2K} \sum_k \left(\mathbf{1} + \log \Sigma_{\theta,k} - \mu_{\theta,k}^2 - \Sigma_{\theta,k}\right).
\end{align*}
The third loss term is to encourage the model to learn a more interpretable knowledge state. 
Assume that we are given a mapping from exercises to KCs, which can be obtained using the LLM-based method from \cite{Ozyurt2025} if it is not available.
Denote this mapping as $Q(a) \in \{0,1\}^K$, where $Q_k(a) = 1$ if exercise $a$ targets KC $k$ and $Q_k(a) = 0$ otherwise.
Then, we can define a loss term which encourages the model to learn a knowledge state where each component corresponds to a specific KC,
\begin{align*}
  L_3(\theta) &= - \frac{1}{K}\sum_k Q_k(a) \log \sigma(A_\theta(a)_k) \\
  & \qquad \qquad + (1 - Q_k(a)) \log (1 - \sigma(A_\theta(a)_k)).
  \end{align*}
That is, we use a binary cross-entropy loss to encourage the model to learn a knowledge state which agrees with the exercise-KC mapping. In practice, depending on how sparse $Q$ is, it may also be useful to proportionately scale the loss on the non-zero entries.
The total loss is given by $L(\theta) = L_1(\theta) + \lambda L_2(\theta) + \gamma L_3(\theta)$, where $\lambda$ and $\gamma$ are hyperparameters which control the trade-off between the different losses and can be tuned depending on desired behavior.

\section{Exercise Recommendation}\label{sec:solution}
\subsection{Monte Carlo Tree Search}
Since the knowledge state is not directly observable, an optimal planner for a POMDP can either use the entire history of actions and observations, or it can maintain some belief over the knowledge state 
(see for example \cite{Bertsekas2012}). Both of these alternatives tend to scale poorly with respect to the history length and dimensions of the POMDP, which in our case can be quite large. 
Instead, we use a Monte Carlo Tree Search (MCTS) method to approximately solve the POMDP. This has been shown to be effective for large POMDPs in other domains such as robotics and games, see \cite{Silver2016}.
In particular, we use double progressive widening from \cite{Couetoux2011}, which is a method for improving the scalability of MCTS in large state and action spaces.

We do not go into much detail on MCTS here, see \cite{Browne2012} and \cite{Swiechowski2022} for surveys. The main idea is to build a search tree where each node corresponds to a knowledge state, and each edge corresponds to an exercise recommendation. The tree is built by simulating trajectories of the POMDP, and using the observed rewards to update the values of the nodes and edges in the tree.
Progressive widening is a method for building a search tree in large or continuous spaces, by alternating between sampling new states and sampling states already in the tree. This allows the search tree to grow in a more balanced way, and to focus on promising regions of the state and action spaces.
We give a high-level overview of the MCTS algorithm here:
\begin{itemize}
  \item \textit{Phase 1: Progressive Widening (Action Generation)}: We sample new exercises from the exercise embedding space and add them to the tree as new edges, while also sampling existing edges in the tree.
  \item \textit{Phase 2: Action Selection (UCB)}: We select an exercise to recommend based on the Upper Confidence Bound (UCB) algorithm, which balances exploration and exploitation.
  \item \textit{Phase 3: Stochastic Generative Model (Rollout)}: We use the transition and observation models to simulate the student's response to the recommended exercise, and to update the knowledge state accordingly.
  \item \textit{Phase 4: Reward Calculation}: We compute the reward for the recommended exercise and knowledge state.
  \item \textit{Phase 5: Recursive Traversal \& Tree Update}: We recursively traverse the tree based on the simulated trajectory, updating the node and edge values.
\end{itemize}

\subsection{Dealing with Continuous Spaces}
In much of the exercise recommendation literature, the action space is discrete, as it corresponds to a finite set of exercises. 
We use a continuous embedding space as our action space, which has several benefits as mentioned previously.
However, when we actually recommend an exercise to the student, we need to map the continuous action back to a discrete exercise, or we may end up recommending an exercise which does not exist or is nonsensical. We do this by finding the exercise in our exercise set whose embedding is closest to the continuous action, which can be done efficiently using a nearest neighbor search method like FAISS (\cite{Johnson2019}).

Our state space is also continuous, which allows us to model the student's knowledge state in a more flexible way. 
However, in practice we can identify each knowledge state node with the exercise-answer history which led to it, which also leads to a discrete tree structure.

\section{Experiments}\label{sec:experiments}

We train our model using the XES3G5M dataset \cite{Liu2023}, which contains student interactions from an online math learning platform. We use the pre-trained exercise embeddings from \cite{Ozyurt2025}, which are trained on the same dataset. We use $\lambda = \gamma = 0.1$ for the hyperparameters, and we train the model using the Adam optimizer for 200 epochs or until 10 epochs without improvement in the validation loss. 
\subsection{Knowledge Tracing}
We evaluate our model on the task of next-answer prediction, and compare it to several baselines. We compare against DeepIRT \cite{Yeung2019DeepIRT}, DKT \cite{Piech2015DKT}, and AKT \cite{Ghosh2020}, both with and without the trained embeddings. As observed in \cite{Ozyurt2025}, even more traditional KT methods can reach near state-of-the-art predictive performance when equipped with the trained embeddings,
so unsurprisingly we find that our model also achieves strong predictive performance. We provide the area under the receiver operating characteristic curve (AUC) for each model, which is the standard metric in the KT literature. The curve plots the true positive rate against the false positive rate, and the area below the curve varies from 0.5 (random guessing) to 1.0 (perfect classification). The results are shown in Table \ref{tab:results}.

\begin{table}[h]
\caption{Next-Answer Prediction Results}
\label{tab:results}
\begin{center}
\begin{tabular}{lcc}
\hline
\textbf{Model} & \textbf{AUC} \\
\hline
DeepIRT & 0.77 \\
DeepIRT + Embeddings & 0.83 \\
DKT & 0.78 \\
DKT + Embeddings & 0.82 \\
AKT & 0.82 \\
AKT + Embeddings & 0.83 \\
Our Model & 0.82 \\
\hline
\end{tabular}
\end{center}
\end{table}

\subsection{Exercise Recommendation}
\begin{figure}[h]
\begin{center}
\includegraphics[width=0.48\textwidth]{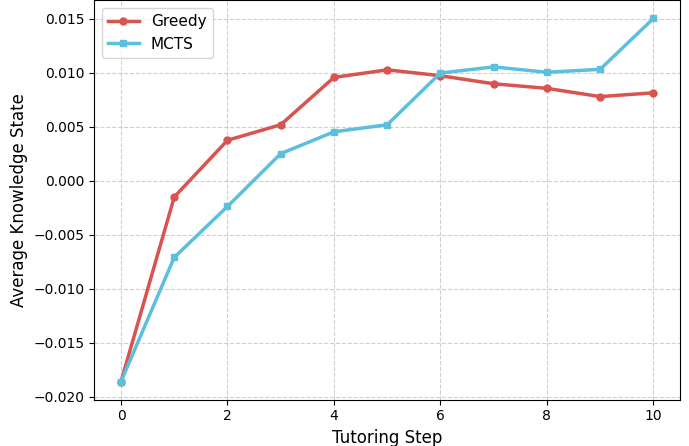}
\caption{Knowledge Gain of MCTS-based Recommender vs Greedy Recommender in Simulated Environment}
\label{fig:simulated_recommendation_knowledge}
\end{center}
\end{figure}

\begin{figure}[h]
\begin{center}
\includegraphics[width=0.48\textwidth]{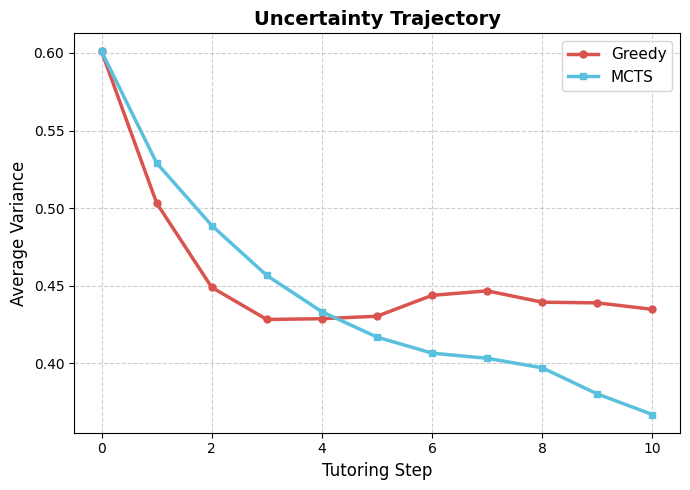}
\caption{Uncertainty of MCTS-based Recommender vs Greedy Recommender in Simulated Environment}
\label{fig:simulated_recommendation_uncertainty}
\end{center}
\end{figure}

We first evaluate our exercise recommender in a simulated environment, where we simulate a student using the same transition and observation models that we use for our POMDP.
While studies in real-world classroom settings are necessary to validate the effectiveness of the whole framework, these simulation results at least demonstrate the benefit of the proposed MCTS method.
We use a rollout depth of 5 for the MCTS planner. We show the average reward obtained by our MCTS-based recommender compared to a greedy recommender which recommends the exercise with the highest expected reward according to the current knowledge state. Our MCTS-based recommender soon achieves a higher average reward, which indicates that it is able to plan ahead and recommend exercises that lead to greater improvements in the student's knowledge state.
In Figure \ref{fig:simulated_recommendation_knowledge}, our reward function is defined as the expected improvement in the knowledge state, while in Figure \ref{fig:simulated_recommendation_uncertainty}, our reward function is defined as the negative entropy of the knowledge state distribution. In both cases, we divide the reward by the number of KCs to make it more comparable across different settings.
 While the final knowledge gap (0.015 for ours compared to 0.008 for greedy) seems small, after putting this through the trained observation model in \eqref{eq:observation_prob}, this corresponds roughly to a 5\% higher predicted score across the whole exercise set.

We also find in practice that the MCTS-based recommender gives much more reasonable recommendations - the greedy recommender will often repeat the same exercise multiple times in a row to target a specific KC, while neglecting the other KCs. On the other hand, the MCTS-based recommender tends to recommend a more diverse set of exercises.

\begin{figure}[h]
\begin{center}
\includegraphics[width=0.48\textwidth]{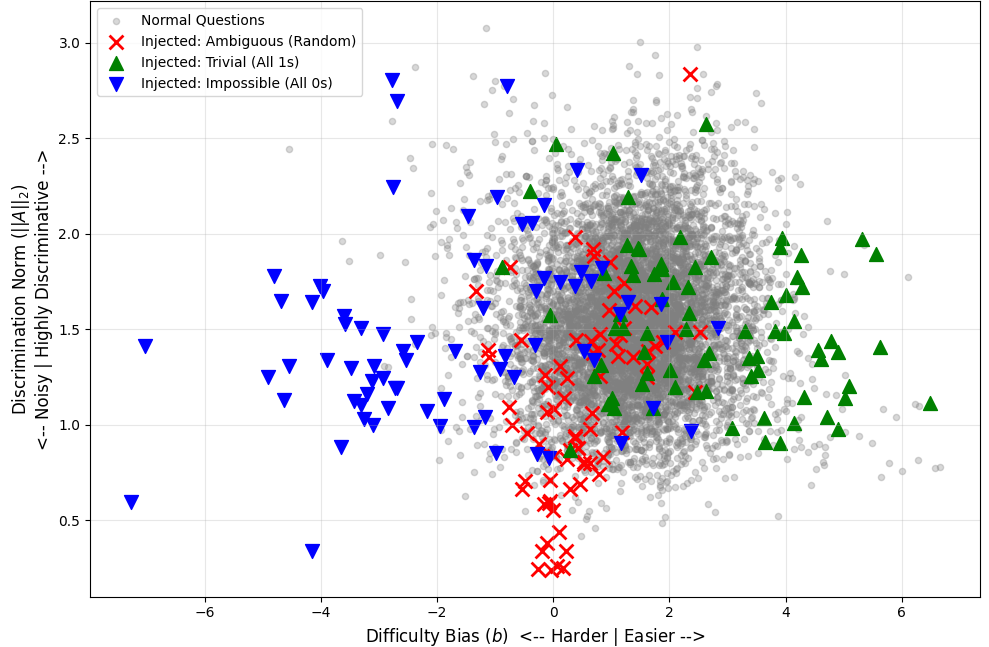}
\caption{Exercise Quality Evaluation: $A_\theta(a)$ and $b_\theta(a)$}
\label{fig:exercise_quality}
\end{center}
\end{figure}

Finally, we show that our POMDP formulation can be used to evaluate the quality of exercises in a principled way, and to improve the exercise set.
In particular, we can evaluate the $A_\theta(a)$ and $b_\theta(a)$ parameters for each exercise, which indicate how well the exercise can discriminate between students with different knowledge states and how difficult the exercise is, respectively. We alter the training set to create ``bad'' questions in 3 different categories, each compromising 1\% of the training set.
\begin{enumerate}
  \item [(i)] Ambiguous questions: we simulate a question $a$ being ambiguous by randomly changing all of the answers to this question to 0 or 1. We expect that for such a question, the discrimination vector $A_\theta(a)$ will have a small 2-norm, as the predicted probability of success should not change significantly with knowledge. For example, for a true/false question with insufficient information, students would guess true or false with roughly 50\% probability.
  \item [(ii)] Impossible questions: we simulate a question $a$ being too hard by changing all of the answers to this question to 0. We expect that the difficulty parameter $b_\theta(a)$ will be very negative. For example, a question which has misleading wording or one which requires skills outside the scope of the course, and most students would answer incorrectly.
  \item [(iii)] Trivial questions: we simulate a question being too easy by changing all of its answers to 1, and expect a very positive value for $b_\theta(a)$. For example a question which contains the answer, or is common sense.
\end{enumerate}
The results are shown in Figure \ref{fig:exercise_quality}. The majority of the altered questions lie in the expected regions: ambigious questions towards the bottom, impossible to the right, and trivial to the left.

\section{Conclusion}\label{sec:conclusion}
We developed a framework for modelling knowledge tracing and exercise recommendation using POMDPs, leveraging recent results in skill-aligned question embeddings. We proposed a Monte-Carlo tree search algorithm for planning and compared its simulated performance with a greedy algorithm.
Our model has interpretable components, including discrimination and difficulty parameters for each question which can be used to improve the question set. While achieving competitive performance in knowledge tracing tasks, our model is more interpretable than pure deep learning methods, which we hope will increase its utility for instructors.
Future work includes comparison with other exercise recommenders, especially in real classroom settings. We also wish to study further student-by-student personalization, and incorporating large language models for question generation and student simulation.
\section*{DECLARATION OF GENERATIVE AI AND AI-ASSISTED TECHNOLOGIES IN THE WRITING PROCESS}
During the preparation of this work, the authors used Google Gemini for proofreading and language suggestions. After using this tool, the authors reviewed and edited the content as needed and take full responsibility for the content of the publication.
\bibliography{ifacconf}             % bib file to produce the bibliography

\begin{thebibliography}{26}
\providecommand{\natexlab}[1]{#1}
\providecommand{\url}[1]{\texttt{#1}}
\providecommand{\urlprefix}{URL }
\expandafter\ifx\csname urlstyle\endcsname\relax
  \providecommand{\doi}[1]{doi:\discretionary{}{}{}#1}\else
  \providecommand{\doi}{doi:\discretionary{}{}{}\begingroup \urlstyle{rm}\Url}\fi

\bibitem[{Abdelrahman et~al.(2023)Abdelrahman, Wang, and Nunes}]{Abdelrahman2023}
Abdelrahman, G., Wang, Q., and Nunes, B. (2023).
\newblock Knowledge tracing: A survey.
\newblock \emph{ACM Computing Surveys}, 55(11).

\bibitem[{Ai et~al.(2019)Ai, Chen, Guo, Zhao, Wang, Fu, and Wang}]{Ai2019ConceptAwareDK}
Ai, F., Chen, Y., Guo, Y., Zhao, Y., Wang, Z., Fu, G., and Wang, G. (2019).
\newblock Concept-aware deep knowledge tracing and exercise recommendation in an online learning system.
\newblock In \emph{Educational Data Mining}.

\bibitem[{Bertsekas(2012)}]{Bertsekas2012}
Bertsekas, D.P. (2012).
\newblock \emph{Dynamic Programming and Optimal Control}, volume~1.
\newblock Athena Scientific, Belmont, MA, 3rd edition.

\bibitem[{Browne et~al.(2012)Browne, Powley, Whitehouse, Lucas, Cowling, Rohlfshagen, Tavener, Perez~Liebana, Samothrakis, and Colton}]{Browne2012}
Browne, C., Powley, E., Whitehouse, D., Lucas, S., Cowling, P., Rohlfshagen, P., Tavener, S., Perez~Liebana, D., Samothrakis, S., and Colton, S. (2012).
\newblock A survey of monte carlo tree search methods.
\newblock \emph{IEEE Transactions on Computational Intelligence and AI in Games}, 4:1, 1--43.

\bibitem[{Cai et~al.(2019)Cai, Zhang, and Dai}]{Cai2019}
Cai, D., Zhang, Y., and Dai, B. (2019).
\newblock Learning path recommendation based on knowledge tracing model and reinforcement learning.
\newblock In \emph{International Conference on Computer and Communications}, 1881--1885.

\bibitem[{Corbett and Anderson(1995)}]{Corbett1995KnowledgeTM}
Corbett, A.T. and Anderson, J.R. (1995).
\newblock Knowledge tracing: Modeling the acquisition of procedural knowledge.
\newblock \emph{User Modeling and User-Adapted Interaction}, 4, 253--278.

\bibitem[{Cou\"{e}toux et~al.(2011)Cou\"{e}toux, Hoock, Sokolovska, Teytaud, and Bonnard}]{Couetoux2011}
Cou\"{e}toux, A., Hoock, J.B., Sokolovska, N., Teytaud, O., and Bonnard, N. (2011).
\newblock Continuous upper confidence trees.
\newblock In \emph{International Conference on Learning and Intelligent Optimization}, 433--445. Springer-Verlag, Berlin, Heidelberg.

\bibitem[{Ghosh et~al.(2020)Ghosh, Heffernan, and Lan}]{Ghosh2020}
Ghosh, A., Heffernan, N., and Lan, A.S. (2020).
\newblock Context-aware attentive knowledge tracing.
\newblock In \emph{ACM SIGKDD International Conference on Knowledge Discovery \& Data Mining}, 2330--2339. Association for Computing Machinery, New York, NY, USA.

\bibitem[{Johnson et~al.(2019)Johnson, Douze, and J{\'e}gou}]{Johnson2019}
Johnson, J., Douze, M., and J{\'e}gou, H. (2019).
\newblock Billion-scale similarity search with {GPUs}.
\newblock \emph{IEEE Transactions on Big Data}, 7(3), 535--547.

\bibitem[{Kim et~al.(2021)Kim, Kim, and Kim}]{Kim2021}
Kim, S., Kim, W., and Kim, H. (2021).
\newblock Learning path construction using reinforcement learning and {B}loom's taxonomy.
\newblock In \emph{Intelligent Tutoring Systems}, 267--278. Springer-Verlag, Berlin, Heidelberg.

\bibitem[{Kingma and Welling(2022)}]{Kingma2022}
Kingma, D.P. and Welling, M. (2022).
\newblock Auto-encoding variational bayes.
\newblock \urlprefix\url{https://arxiv.org/abs/1312.6114}.

\bibitem[{Koedinger et~al.(2012)Koedinger, Corbett, and Perfetti}]{Koedinger2012}
Koedinger, K.R., Corbett, A.T., and Perfetti, C. (2012).
\newblock The knowledge-learning-instruction framework: Bridging the science-practice chasm to enhance robust student learning.
\newblock \emph{Cognitive Science}, 36(5), 757--798.

\bibitem[{Liu et~al.(2023)Liu, Liu, Guo, Chen, Huang, Zhao, Tang, Luo, and Weng}]{Liu2023}
Liu, Z., Liu, Q., Guo, T., Chen, J., Huang, S., Zhao, X., Tang, J., Luo, W., and Weng, J. (2023).
\newblock {XES3G5M}: A knowledge tracing benchmark dataset with auxiliary information.
\newblock In A.~Oh, T.~Naumann, A.~Globerson, K.~Saenko, M.~Hardt, and S.~Levine (eds.), \emph{Advances in Neural Information Processing Systems}, volume~36, 32958--32970. Curran Associates, Inc.

\bibitem[{{National Governors Association Center for Best Practices}(2010)}]{CommonCoreStateStandard}
{National Governors Association Center for Best Practices} (2010).
\newblock \emph{Common Core State Standards for Mathematics}.

\bibitem[{Ozyurt et~al.(2026)Ozyurt, Almaci, Feuerriegel, and Sachan}]{Ozyurt2026Personalized}
Ozyurt, Y., Almaci, T., Feuerriegel, S., and Sachan, M. (2026).
\newblock Personalized exercise recommendation with semantically-grounded knowledge tracing.
\newblock In \emph{Conference on Neural Information Processing Systems}.

\bibitem[{Ozyurt et~al.(2025)Ozyurt, Feuerriegel, and Sachan}]{Ozyurt2025}
Ozyurt, Y., Feuerriegel, S., and Sachan, M. (2025).
\newblock Automated knowledge concept annotation and question representation learning for knowledge tracing.
\newblock \urlprefix\url{https://arxiv.org/abs/2410.01727}.

\bibitem[{Piech et~al.(2015)Piech, Bassen, Huang, Ganguli, Sahami, Guibas, and Sohl-Dickstein}]{Piech2015DKT}
Piech, C., Bassen, J., Huang, J., Ganguli, S., Sahami, M., Guibas, L., and Sohl-Dickstein, J. (2015).
\newblock Deep knowledge tracing.
\newblock In C.~Cortes, N.~Lawrence, D.~Lee, M.~Sugiyama, and R.~Garnett (eds.), \emph{Advances in Neural Information Processing Systems}, volume~28. Curran Associates, Inc.

\bibitem[{Rafferty et~al.(2016)Rafferty, Brunskill, Griffiths, and Shafto}]{Rafferty2016}
Rafferty, A.N., Brunskill, E., Griffiths, T.L., and Shafto, P. (2016).
\newblock Faster teaching via {POMDP} planning.
\newblock \emph{Cognitive Science}, 40(6), 1290--1332.

\bibitem[{Rasch(1993)}]{Rasch1993ProbabilisticMF}
Rasch, G. (1993).
\newblock \emph{Probabilistic Models for Some Intelligence and Attainment Tests}.
\newblock ERIC.

\bibitem[{Shen et~al.(2024)Shen, Liu, Huang, Zheng, Yin, Wang, and Chen}]{Shen2024}
Shen, S., Liu, Q., Huang, Z., Zheng, Y., Yin, M., Wang, M., and Chen, E. (2024).
\newblock A survey of knowledge tracing: Models, variants, and applications.
\newblock \emph{IEEE Transactions on Learning Technologies}, 17, 1898--1919.

\bibitem[{Silver et~al.(2016)Silver, Huang, Maddison, Guez, Sifre, Van Den~Driessche, Schrittwieser, Antonoglou, Panneershelvam, Lanctot, Dieleman, Grewe, Nham, Kalchbrenner, Sutskever, Lillicrap, Leach, Kavukcuoglu, Graepel, and Hassabis}]{Silver2016}
Silver, D., Huang, A., Maddison, C.J., Guez, A., Sifre, L., Van Den~Driessche, G., Schrittwieser, J., Antonoglou, I., Panneershelvam, V., Lanctot, M., Dieleman, S., Grewe, D., Nham, J., Kalchbrenner, N., Sutskever, I., Lillicrap, T., Leach, M., Kavukcuoglu, K., Graepel, T., and Hassabis, D. (2016).
\newblock Mastering the game of {G}o with deep neural networks and tree search.
\newblock \emph{Nature}, 529, 484--489.

\bibitem[{Wang and Heffernan(2012)}]{Wang2012}
Wang, Y. and Heffernan, N.T. (2012).
\newblock Leveraging first response time into the knowledge tracing model.
\newblock In \emph{Educational Data Mining}.

\bibitem[{Yeung(2019)}]{Yeung2019DeepIRT}
Yeung, C.K. (2019).
\newblock Deep-irt: Make deep learning based knowledge tracing explainable using item response theory.
\newblock In \emph{Educational Data Mining}.

\bibitem[{Yin et~al.(2023)Yin, Dai, Huang, Shen, Wang, Liu, Chen, and Li}]{Yin2023}
Yin, Y., Dai, L., Huang, Z., Shen, S., Wang, F., Liu, Q., Chen, E., and Li, X. (2023).
\newblock Tracing knowledge instead of patterns: Stable knowledge tracing with diagnostic transformer.
\newblock In \emph{Proceedings of the ACM Web Conference 2023}, 855--864. Association for Computing Machinery, New York, NY, USA.

\bibitem[{Zhang et~al.(2017)Zhang, Shi, King, and Yeung}]{Zhang2017}
Zhang, J., Shi, X., King, I., and Yeung, D.Y. (2017).
\newblock Dynamic key-value memory networks for knowledge tracing.
\newblock In \emph{Proceedings of the 26th International Conference on World Wide Web}, 765--774.

\bibitem[{Świechowski et~al.(2022)Świechowski, Godlewski, Sawicki, and Mańdziuk}]{Swiechowski2022}
Świechowski, M., Godlewski, K., Sawicki, B., and Mańdziuk, J. (2022).
\newblock Monte carlo tree search: a review of recent modifications and applications.
\newblock \emph{Artificial Intelligence Review}, 56, 2497--2562.

\end{thebibliography}
                                                     % with bibtex (preferred)

\end{document}